\documentclass[aps, twocolumn, groupedaddress, floatfix, longbibliography]{revtex4-2}

\usepackage{amsmath}
\usepackage{amssymb}
\usepackage{enumitem}
\usepackage{graphicx}
\usepackage{float}
\usepackage[english]{babel}
\usepackage{dsfont}
\usepackage{epstopdf}
\usepackage{soul}
\usepackage{color}
\usepackage{braket}
\usepackage[normalem]{ulem}
\usepackage[colorlinks=true,
            linkcolor=blue,
            urlcolor=blue,
            citecolor=blue]{hyperref}

\newcommand{\dd}[3][]{\frac{\text{d}^{#1} #2}{\text{d} {#3}^{#1}}}

\emergencystretch=\maxdimen
\begin{document}
\title{Realization of a Hofstadter Lattice with Counterpropagating Topological Edge States in Laser-Written Optical Waveguide Arrays}

\author{Trideb Shit}
\affiliation{Department of Physics, Indian Institute of Science, Bangalore 560012, India}

\author{Sebabrata~Mukherjee}
\email{mukherjee@iisc.ac.in}
\affiliation{Department of Physics, Indian Institute of Science, Bangalore 560012, India}

\begin{abstract}
The Harper–Hofstadter model, describing a two-dimensional lattice in a uniform transverse magnetic field, is a powerful testbed for topological physics; yet its realization with topologically nontrivial bands in optical waveguide arrays has remained elusive. Here, we implement a uniform synthetic flux of $\pi/2$ per plaquette in a femtosecond laser-written square waveguide lattice. Circularly curved waveguide trajectories and periodic refractive-index modulation generate complex-valued couplings through resonant modulation-assisted tunneling, making the lattice a Floquet realization of the Hofstadter model. Using phase-tunable two-site input states, we tune the relative excitation of counterpropagating topological edge states residing in two distinct quasienergy gaps and image their propagation. Our results provide a platform for exploring phenomena arising from synthetic magnetic flux in nonlinear and non-Hermitian waveguide arrays.
\end{abstract}

\maketitle

\section{Introduction}

In the quantum Hall effect~\cite{klitzing1980new}, a spatially uniform magnetic field breaks time-reversal symmetry in a two-dimensional electron gas, giving rise to disorder-robust chiral edge states. On a square lattice, this phenomenon is captured by the Harper–Hofstadter model~\cite{hofstadter1976energy, harper1955single}, in which the magnetic field introduces Peierls phases~\cite{peierls1933theorie} on the tunneling amplitudes. For a rational flux per plaquette, the spectrum splits into magnetic Bloch bands that can carry nonzero Chern numbers~\cite{thouless1982quantized}, providing a paradigmatic example of a topological lattice system. 

For charge-neutral particles, a synthetic magnetic flux requires engineering complex-valued tunneling amplitudes~\cite{fang2012realizing, longhi2013effective, mukherjee2018experimental, aidelsburger2018artificial, parto2019observation}, such that a particle encircling a plaquette acquires an Aharonov–Bohm-like phase. 
Harper–Hofstadter physics has been explored with ultracold atoms~\cite{aidelsburger2013realization, miyake2013realizing}, in coupled ring resonators~\cite{hafezi2013imaging, mittal2014topologically}, and circuit~\cite{ningyuan2015time} lattices. Further realizations include a quarter-flux microwave cavity array, in which time-reversal symmetry is broken by magnetic yttrium–iron–garnet spheres~\cite{owens2018quarter}, and, more recently, in one-dimensional multilayer photonic crystals with a geometry-encoded synthetic dimension~\cite{linn2026topological}.

Among photonic systems, optical waveguide arrays have been a major platform for topological photonics~\cite{lu2014topological, ozawa2019topological, price2022roadmap}, offering sharp lattice boundaries, individually addressable sites, controllable disorder, and direct imaging of the propagated edge states. 
These arrays have enabled extensive studies of chiral Floquet topological edge states~\cite{rechtsman2013photonic,mukherjee2017experimental, maczewsky2017observation, guglielmon2018photonic}, as well as topological phenomena in the presence of disorder~\cite{stutzer2018photonic}, nonlinearity~\cite{smirnova2020nonlinear, mukherjee2020observation, maczewsky2020nonlinearity, mukherjee2023period}, and non-Hermiticity~\cite{zeuner2015observation, weimann2017topologically}.
Specifically, helical modulation of waveguide trajectories realizes a photonic Floquet Chern insulator~\cite{rechtsman2013photonic, guglielmon2018photonic}, while stepwise modulation of the couplings gives rise to anomalous Floquet topological phases with no static counterpart~\cite{mukherjee2017experimental, maczewsky2017observation}.
These arrays have also been used to realize strain-induced pseudomagnetic fields within the low-energy continuum description~\cite{rechtsman2013strain},  Aharonov–Bohm cages at $\pi$ flux in rhombic lattices~\cite{mukherjee2018experimental, kremer2020square, caceres2022controlled}, and topological edge states in driven square lattices with $\pi$ flux per plaquette~\cite{rajeevan2026observation}.

Despite these advances, the experimental realization of a two-dimensional Harper–Hofstadter lattice with topologically nontrivial bands in optical waveguide arrays remains challenging.
In waveguide arrays, a synthetic flux can be generated by periodically modulating the lattice along the propagation direction~\cite{longhi2013effective, mukherjee2018experimental}, with each tunneling phase set by the local modulation phase. This flux relies neither on magnetic materials~\cite{raghu2008analogs, wang2009observation, owens2018quarter} nor on a pseudospin degree of freedom~\cite{hafezi2013imaging, mittal2014topologically, ningyuan2015time}. Consequently, a single Hofstadter sector is achieved for forward-propagating light at optical frequencies, whose backward-propagating time-reversed partner is strongly suppressed in the paraxial regime. The topological invariant of each gap then defines the transverse propagation direction of the robust edge states.

Here, we realize a uniform $\pi/2$ synthetic magnetic flux per plaquette in a two-dimensional square waveguide lattice using resonant modulation-assisted tunneling~\cite{mukherjee2015modulation}. As the flux originates from a periodic drive, the system is a Floquet realization of the Hofstadter model, characterized by a quasienergy spectrum defined modulo the driving frequency. At this flux, the topological invariants dictate that the two quasienergy gaps host edge states of opposite chirality.  Using phase-tunable two-site inputs, we tune the relative weight of the edge states in the quasienergy gaps and observe the resulting 
transport of the edge intensity in opposite directions along the same boundary, consistent with the bulk–boundary correspondence.

\begin{figure*}[t]
\includegraphics[width=0.92\linewidth]{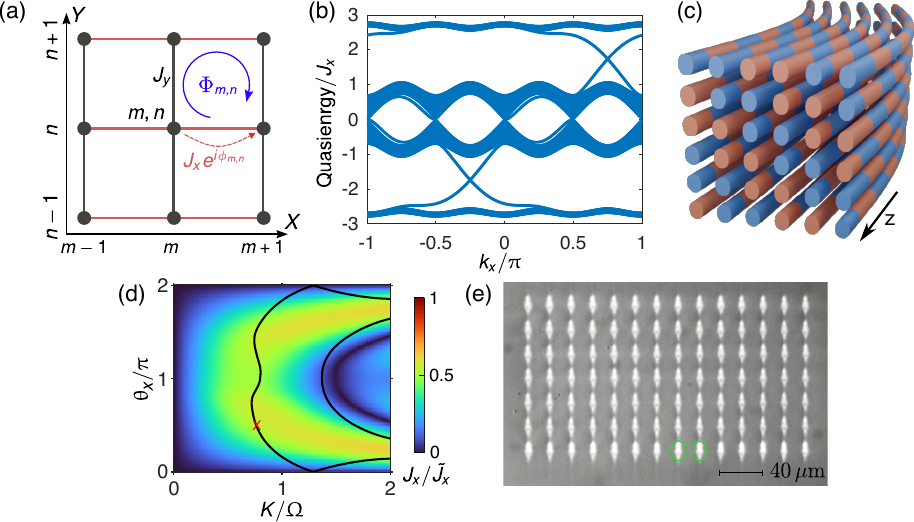}
\caption{(a) Schematic of a square lattice with a uniform magnetic flux $\Phi$ per plaquette.
(b) Quasienergy spectrum at $\Phi=\pi/2$ for a strip geometry with periodic boundary conditions along the $x$ direction, using the experimentally realized parameters. 
(c) Photonic implementation of (a). All waveguide paths are circularly bent. The red and blue colors indicate the square-wave modulation of the refractive index of each waveguide along $z$.
(d) Numerically calculated variation of the effective coupling amplitude along the $x$ direction ($J_x/\tilde{J}_x$) as a function of the modulation phase and driving amplitude.
The red cross indicates the experimentally realized value. The contour lines indicate where $J_y/\tilde{J}_y$ and $J_x/\tilde{J}_x$ are equal.
(e) {White-light transmission microscope image} of the cross-section of a laser-fabricated waveguide lattice. The green circles mark the input excitation sites. 
}
\label{LF_model_fig}
\end{figure*}

\section{Photonic Hofstadter Lattice}
Consider the propagation of low-power monochromatic optical fields in a square lattice composed of evanescently coupled single-mode optical waveguides. The lattice sites are denoted by the indices $\{m, \, n\}$ along the $x$ and $y$ axes, respectively. 
Within the scalar-paraxial approximation, the evolution of the optical field envelope ${\psi}$ is governed by the following coupled-mode equations~\cite{garanovich2012light}
\begin{eqnarray}
i\dd{}{z}{\psi}_{m,n} =& - \beta_{m,n}(z) {\psi}_{m,n} - \tilde{J}_x \Big ( {\psi}_{m+1,n} + {\psi}_{m-1,n} \Big) \nonumber\\
&- \tilde{J}_y \Big ( {\psi}_{m,n+1} + {\psi}_{m,n-1} \Big). \label{LE_Ham_Floquet}
\end{eqnarray}
The nearest-neighbor bare coupling strength along the $x$ ($y$) direction is $\tilde{J}_x$ ($\tilde{J}_y$). The on-site propagation constant of the $(m,\, n)$-th waveguide is modulated as $\beta_{m,n}(z) = m\Delta + K f(\Omega z + m\theta_x+n\theta_y)$ along the propagation direction $z$, where $\theta_x$ and $\theta_y$ are the modulation phases. The linear on-site energy gradient $\Delta \gg \tilde{J}_{x}$ is sufficiently strong to induce Wannier-Stark localization~\cite{mukherjee2015modulation} along the horizontal $x$ axis. 
Here, $f$ denotes a periodic modulation of $\beta$ with amplitude $K$ and resonant frequency $\Omega \!=\! \nu \Delta$ ($\nu \in \mathbb{Z}$), which can restore tunneling with complex-valued effective couplings (see below).

In the high-frequency resonant driving limit $\Omega \! \gg \! \tilde{J}_{x\, (y)}$, using the gauge transformation 
$\psi_{m,n} \!\rightarrow \! {\Psi}_{m,n} \exp{\big[i\int^z\text{d}z'\beta_{m,n}(z') \big]}$, and applying Floquet theory~\cite{Suppmat},
Eq.~\eqref{LE_Ham_Floquet} can be written as
\begin{align}
i \dd{}{z} \Psi_{m,n} =&  -J_x \Big (e^{-i\phi_{m,n}}  \Psi_{m+1,n} +  e^{i\phi_{m,n}} \Psi_{m-1,n}\Big)   \nonumber\\
 &-J_y \Big (\Psi_{m,n+1} + \Psi_{m,n-1} \Big). \label{LE_Ham_toy}
\end{align}
Evidently, complex-valued couplings appear along the $x$ direction. A schematic of the effective model [Eq.~\eqref{LE_Ham_toy}] is shown in Fig.~\ref{LF_model_fig}(a). Considering $f(z)$ as a square-wave function, as in our experiments, the coupling phase along the horizontal axis is given by $\phi_{m,n} \!=\! \nu (m\theta_x+n\theta_y+\theta_x/2)$. 
The driving parameters determine the amplitude of the effective coupling strengths $J_{x \, (y)}$, which can also be expressed analytically, as shown in the 
Supplementary Sec.~II.
It is straightforward to see that the flux per plaquette is $\Phi_{m,n} = \nu \theta_y$.

The quasienergy spectrum for the driven square lattice can be obtained by diagonalizing the evolution operator $\hat{U}(z_0)=\mathcal{T}\exp{\big(-i \int_0^{z_0} {\text{d}}\tilde{z} \, H(\tilde{z}) \big)}$ over one driving period, where $z_0=2\pi/\Omega$ is the driving period, and $\mathcal{T}$ is the $z$ ordering. 
For a uniform spatial flux, $\Phi = 2\pi p/q$, where $p,q\in \mathbb{Z}$, the bulk band of the system splits into $q$ Floquet minibands, and when the Chern number of a miniband is nonzero, a finite-size system supports chiral topological edge states.
For $\Phi=\pi/2$ flux, the Chern numbers of the upper and lower quasienergy bands are $-1$, whereas, it is $+2$ for the middle composite bands~\cite{fukui2005chern}.
To understand the dispersion of the bulk and edge modes, we consider a strip geometry that is periodic along the $x$ axis and finite along the vertical $y$ axis.  
The spectrum for the strip geometry is shown in Fig.~\ref{LF_model_fig}(b). As indicated in the figure, chiral topological edge modes reside on both quasienergy band gaps around $\pm 1.7\, J_x$. 
Edge wave packets at these two band gaps propagate in opposite directions on a given lattice boundary.
In other words, the Floquet winding numbers~\cite{rudner2013anomalous} for the quasienergy gaps around $\pm 1.7\, J_x$ are both unity with opposite signs, indicating the presence of counterpropagating chiral topological edge states on a given boundary.

\begin{figure}
\includegraphics[width=1\linewidth]{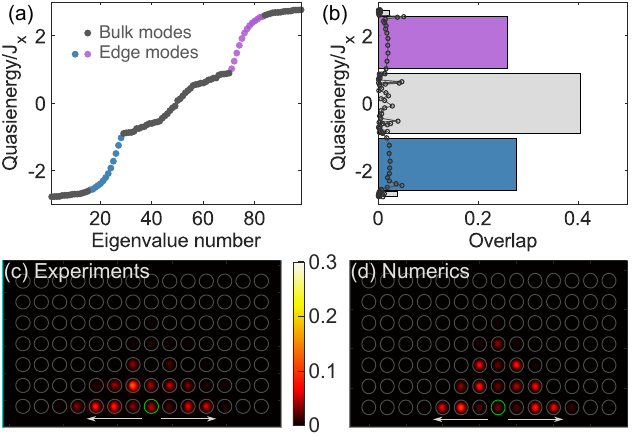}
\caption{(a) Quasienergy spectrum of experimentally realized 
$14 \times 7$ lattice. 
Bulk modes are marked in gray, while edge modes in the upper and lower quasienergy gaps are shown in magenta and blue, respectively. (b)  Overlap of the single-site excitation in (c,d) with the Floquet modes (open circles) and the total overlap with the edge and bulk modes (bars). (c) Experimentally measured output intensity distribution 
for a localized single-site input state excitation 
marked by the green circle.
(d) Numerically obtained output intensity distribution corresponding to (c). }
\label{LF_Clean_OneSite}
\end{figure}

\section{Results}

\subsection{Experimental Design and Implementation}
We employ femtosecond-laser-writing~\cite{davis1996writing} to inscribe waveguide devices in a $76$-mm-long borosilicate glass (Corning Eagle XG) material. In the fabrication process, we use $260$ fs laser pulses at $1030$ nm wavelength, $500$~kHz repetition rate and $202$~mW average power. For these parameters, we obtain tightly-confined single-mode waveguides at the operating wavelength of $\lambda=1030$~nm over a range of translation speeds ($3.5$ to $9$~mm/s). In this range, reducing translation speed almost linearly increases the on-site propagation constant, without significantly affecting the mode field diameters of the guided mode and the inter-waveguide couplings. Each waveguide in the lattice supports a vertically elongated fundamental mode with mode field diameters (MFDs, defined as the diameter at which the intensity falls to $1/e^{2}$ of the peak intensity) of $12.5 \pm 0.3$ and $15.7 \pm 0.4 \, \mu$m. 
The errors indicate the standard deviations of the MFDs over the above speed range of interest; 
see Supplementary Sec.~I.

We fabricate a $14 \times 7$ square lattice comprising $98$ modulated waveguides. Figure~\ref{LF_model_fig}(e) shows its facet image (cross-section), obtained by illuminating the array with broadband visible light, where the vertically elongated nature of the fs-laser-modified regions is clearly visible.
Because the evanescent coupling decays exponentially with inter-waveguide spacing $d$, the elliptical mode  results in a stronger coupling along the vertical axis for equal spacings. We therefore choose a larger vertical spacing, $a_y=23.75\, \mu$m, than horizontal spacing, $a_x=20.72\, \mu$m, to obtain homogeneous couplings $\tilde{J}_{x}=\tilde{J}_{y}=0.04$~mm$^{-1}$. From the $J$ vs $d$ variation, the next-nearest neighbor coupling is estimated to be $J_N \! \approx \! 0.0043$ mm$^{-1}$. Numerical simulations including $J_N$ show that it 
does not have a significant effect on the intensity dynamics over the $76$~mm propagation length.

\begin{figure}[t]
\includegraphics[width=1\linewidth]{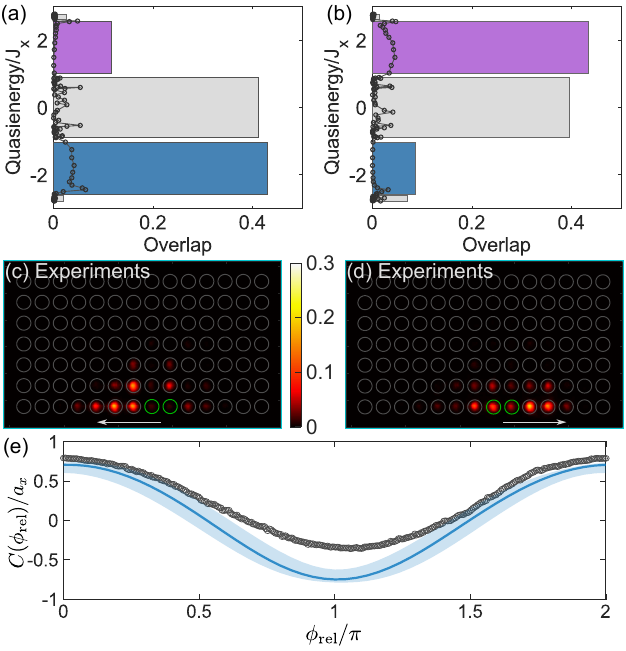}
\caption{(a,b)  Overlap of the two-site input excitation with the Floquet modes (open circles) and total overlap with the bulk and edge modes (bars), for relative phases $\phi_{\rm rel}=0$ and $1.05\pi$, respectively. (c,d) Experimentally measured output intensity distributions for the above relative phases, for which the total light at the left and right edges is maximal. The input sites of the initial state are marked with green circles. 
(e) First moment of the edge intensity $C(\phi_{\text{rel}})$ as a function of the relative optical phase of the two-site excitation. The gray circles and the blue line indicate the measured and calculated values.}
\label{LF_Clean_TwoSite}
\end{figure}

The on-site energy gradient $\Delta$ is experimentally implemented by circularly bending all the waveguides in the lattice along the horizontal direction, as indicated in Fig.~\ref{LF_model_fig}(c).
For a bending radius $R$, the on-site energy gradient experienced by a laser beam of wavelength $\lambda$ propagating through the lattice is given by~\cite{lenz1999bloch} $\Delta = 2\pi n_0 a_x/(\lambda R)$, where $n_0$ is the average refractive index of the glass medium and $a_x \, \ll R$. In our experiments, $n_0 = 1.5$, and the driving frequency was chosen to be $\Omega = 0.385 \, \text{mm}^{-1}$, yielding $R = 495.62$~mm for $\nu=1$. Note that a large $\Omega=9.6 \tilde{J}_{x}$ is chosen to operate in the high-frequency driving limit 
(Supplementary Sec.~III).

The square-wave modulation of $\beta(z)$ 
is realized by varying the waveguide fabrication speed. Specifically, we used $8.5$~mm/s and $4.0$~mm/s as the higher and lower speeds, respectively. In the experiment, we find $K/\Omega = 0.78$; 
see Supplementary Sec.~I
for more details.
The modulation phase $\theta_y \!=\! \pi/2$ was chosen to obtain $\Phi\!=\!\pi/2$ per plaquette. 
Note that $K/\Omega$ determines both $J_x$ and $J_y$, whereas $\theta_{x(y)}$ only influences $J_{x(y)}$. Fig.~\ref{LF_model_fig}(d) shows the variation of $J_x/\tilde{J}_x$ as a function of $K/\Omega$ and $\theta_x$. 
In choosing $K/\Omega$ and $\theta_y$, our aim is to maximize the effective couplings and make them nearly homogeneous within the experimental constraints.
Further increasing $K$ is experimentally challenging because it affects inter-waveguide couplings.

\subsection{Topological Edge States}
We characterize the photonic square lattice by launching light $1030 \pm 2$~nm generated by a supercontinuum source and filtered using an acousto-optic tunable filter (NKT Photonics). 
The measured output intensity distribution after a propagation distance of $76$~mm  is shown in Fig.~\ref{LF_Clean_OneSite}(c) for an input state localized at a single waveguide near the center of the lower edge (see the green circle). Figure~\ref{LF_Clean_OneSite}(d) shows the corresponding intensity pattern obtained numerically, which agrees well with the experimental observation. 
Figure~\ref{LF_Clean_OneSite}(a) shows the quasienergy spectrum of the finite-size lattice realized in the experiment. The bulk modes are shown in gray, whereas the magenta (blue) colored modes in the upper (lower) quasienergy gap are localized on the lattice edges and decay exponentially into the bulk.
For the input state localized at a single site,  bulk and edge modes from the two quasienergy gaps are excited, Fig.~\ref{LF_Clean_OneSite}(b).  
As a result, we observe propagation of light towards both direction of the lattice edge  along with some bulk penetration in Fig.~\ref{LF_Clean_OneSite}(c).
Indeed, since the input state excites edge modes from both band gaps, counter-propagating edge transport is observed in this case. 

\begin{figure}[]
\includegraphics[width=1\linewidth]{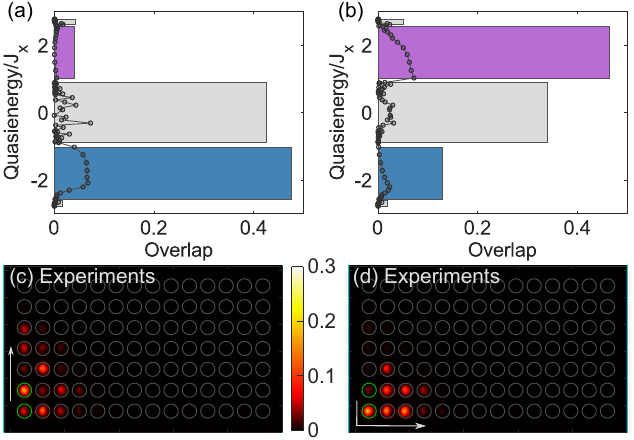}
\caption{(a,b) Same as Fig.~\ref{LF_Clean_TwoSite}(a,b) for input excitation at the lower-left corner. (c,d) Experimentally measured output intensity distribution for a two-site input excitation propagating around a sharp lattice corner, indicating the robustness of topological edge transport. 
}
\label{LF_defect_corner}
\end{figure}

In the case of single-site excitation, the total overlaps with the lower and upper edge modes are comparable, as indicated by the blue and magenta bars in Fig.~\ref{LF_Clean_OneSite}(b). 
A superposition of edge modes of a given quasienergy gap can be predominantly excited by launching light at two neighboring edge sites with equal intensity and a controllable relative optical phase ($\phi_{\text{rel}}$).
In other words, the two-site excitation protocol  enables us to observe each of the counter-propagating topological edge modes as indicated by the overlap calculations in Fig.~\ref{LF_Clean_TwoSite}(a,b). 

To selectively excite the edge states, we split the beam from a supercontinuum source equally into two arms and control the phase of one arm with a spatial light modulator; see the Supplementary Sec.~I.
The two beams are coupled into two adjacent edge waveguides, $a$ and $b$ [green circles in Figs.~\ref{LF_Clean_TwoSite}(c,d)], preparing the input state $|\psi_0\rangle=(|a\rangle+e^{i\phi_{\rm rel}}|b\rangle)/\sqrt{2}$. 
Figs.~\ref{LF_Clean_TwoSite}(c,d) show the output intensity distributions at $\phi_{\text{rel}}=0$ and $1.05 \pi$, for which the output power is maximal at the left and right edges, respectively. In these cases, light propagates predominantly in the clockwise ($-x$) and counterclockwise ($+x$) directions along the same edge.

We quantify the directional edge transport by the first moment of the edge intensity $C(\phi_{\text{rel}})$ about the midpoint of the two-site excitation. 
Thus $C>0$ ($C<0$) indicates a larger edge intensity on the left (right) of the excitation sites.  
As discussed in the Supplementary Sec.~IV.
the first moment of the edge intensity can be expressed as $C(\phi_{\text{rel}})=c_0+c_1\cos(\phi_{\text{rel}}+\theta)$, where the coefficients $c_{\,0,1}$ are real-valued. 
Here, the sinusoidal term arises from interference between the two input channels, whose relative phase controls how the input projects onto the counter-propagating edge states in the two gaps. 
Figure~\ref{LF_Clean_TwoSite}(e) compares the measured $C(\phi_{\text{rel}})$ with the corresponding calculation for a disorder-free lattice (solid line). The measured data follow the predicted sinusoidal dependence, with small deviations that can be attributed to random disorder in the experimental parameters. This is further supported by simulations incorporating such disorder (blue shade), which results in a standard deviation comparable to the magnitude of the deviations observed experimentally.
By contrast, in a square array with zero flux, which does not support edge states, nearly all the light spreads into the bulk, resulting in $C(\phi_{\text{rel}})\approx 0$ for all $\phi_{\text{rel}}$.

Due to their topological robustness, the edge states can propagate around a lattice corner, which acts as a defect. A signature of this robustness is shown by launching light at two vertically adjacent sites at the lower-left corner. Figs.~\ref{LF_defect_corner}(a,b) show the overlap of the input state with the Floquet modes, and Figs.~\ref{LF_defect_corner}(c,d) the corresponding output intensity distributions, for the relative phases $\phi_{\text{rel}}$ that maximize the overlap with the counterclockwise and clockwise edge modes, respectively. In both cases, the light follows the boundary around the corner, in the direction set by $\phi_{\text{rel}}$.
We note that the total bulk overlap remains similar $(\approx 40\%)$ in all our experiments. In future works, exciting more input sites with tailored amplitudes and phases could further reduce the bulk overlap and enhance the selectivity between the two edge modes.

\section{Discussions} 
In conclusion, we have realized a Floquet-engineered Hofstadter lattice with a uniform $\pi/2$ synthetic flux per plaquette in femtosecond laser-written waveguide arrays. Using phase-controlled input states, we have demonstrated counterpropagating  topological edge states residing in two distinct quasienergy gaps. 
This indicates the potential for selectively steering light into different topological edge channels by controlling the input state.
Our approach can be extended to different uniform flux values, including those with $q\!>\!4$, which could enable counterpropagating edge states in more than two band gaps~\cite{hatsugai1993edge}. Furthermore, the local control of the modulation phase enables the engineering of spatially inhomogeneous flux landscapes and, in principle, could be extended to flux profiles that vary along the propagation direction~\cite{powell2026flux}.
Additionally, this work can be important in the investigation of magnetic flux controlled intriguing phenomena in nonlinear~\cite{ezawa2022nonlinearity, ashfield2026quantized} and non-Hermitian~\cite{lin2023manipulating, longhi2025magnetic} waveguide arrays.

\bigskip

{\it Acknowledgments -}  
We sincerely thank Nicholas Smith of Corning Inc.~for providing high-quality glass wafers used in the experiments. 

{\it Funding -} S.M.~gratefully acknowledges support from the Ministry of Education, Government of India, through the STARS program (grant number: MoE-STARS/STARS-2/2023-0716) and the Indian Institute of Science (IISc) through a startup grant. T.S.~thanks IISc for a Ph.D. scholarship

{\it Data Availability -} The data that support the findings of this study are available from the corresponding author upon reasonable request.



%

\bigskip
\clearpage

\newpage

\setcounter{equation}{0}
\renewcommand{\theequation}{S\arabic{equation}}
\setcounter{section}{0}%
    \renewcommand{\thesection}{\Roman{section}}
     \renewcommand{\thesubsection}{\arabic{subsection}}
\setcounter{figure}{0}
\renewcommand{\thefigure}{S\arabic{figure}}
\onecolumngrid
\section*{Supplementary Information \vspace{-3mm}}
\subsection*{\large{Realization of a Hofstadter Lattice with Counterpropagating Topological Edge States\\ in Laser-Written Optical Waveguide Arrays}\vspace{-3mm}}
\subsection*{{Trideb Shit and Sebabrata Mukherjee}\vspace{+5mm}}

\twocolumngrid

\pagenumbering{arabic} 

In the supplementary sections, we first provide further details of the experimental setup, and the measurement of the device parameters of the driven lattice. Then the derivation of the effective Hamiltonian and the justification for the high-frequency driving approximation are presented.
Finally, we show how the first moment of intensity at the lattice edge depends on the relative input phase.

\section{Experimental details}
\label{LSec_expt_details}

\subsection{Experimental probing station}

\begin{figure}
\includegraphics[width=1\linewidth]{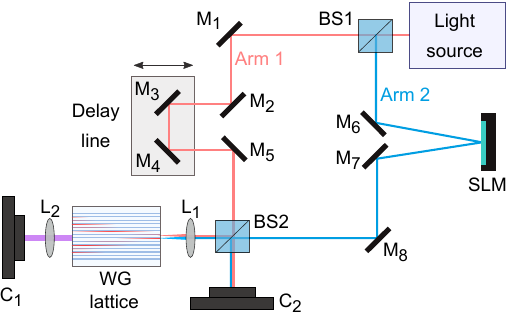}
\caption{A schematic of the 
experimental setup for probing waveguide devices. Horizontally polarized $1030\pm2$~nm light filtered from a super-continuum source is used for all experiments. Here,  M$_{1-8}$ denote silver coated mirrors, BS1,2 are non-polarizing beam splitter cubes,  C$_{1,\,2}$ are CMOS cameras, and the lenses L$_{1,\,2}$ are shown by gray ellipses. A phase-only spatial light modulator (SLM) is used in arm 2 for tuning the relative optical phase of the two-site initial state.
}
\label{LF_expt_setup}
\end{figure}

For all device characterization measurements, we use low-power, horizontally polarized light at $1030\pm2$~nm wavelength, generated by a commercially available supercontinuum source and an acousto-optic modulator (NKT Photonics).
A beam splitter (BS1) divides the light from the source into two beams of equal intensity.
The beam reflected by BS1 is incident on the spatial light modulator (SLM). 
After reflection from the SLM, it passes through beam splitter BS2 and the input lens and reaches the $\pi/2$-flux photonic waveguide (WG) array (referred to as the WG lattice in Fig.~\ref{LF_expt_setup}). The beam transmitted through BS1 follows a separate path through an optical delay line before reaching BS2 and the input lens. The optical delay line is used to equalize the path lengths of the two beams originating from BS1.

The relative phase between the two beams at the input facet of the lattice is determined by the interference pattern observed on camera C2. This is possible because BS2 splits each beam equally, with one output reaching C2 and the other illuminating the lattice. The portion of the light incident on the lattice facet is coupled into two adjacent waveguides and propagates through the array. The output intensity distribution is then recorded using a second CMOS camera, C1. We note that one of the arms is blocked for single-site input excitation.

\subsection{Characterization}
\begin{figure}
\includegraphics[width=1\linewidth]{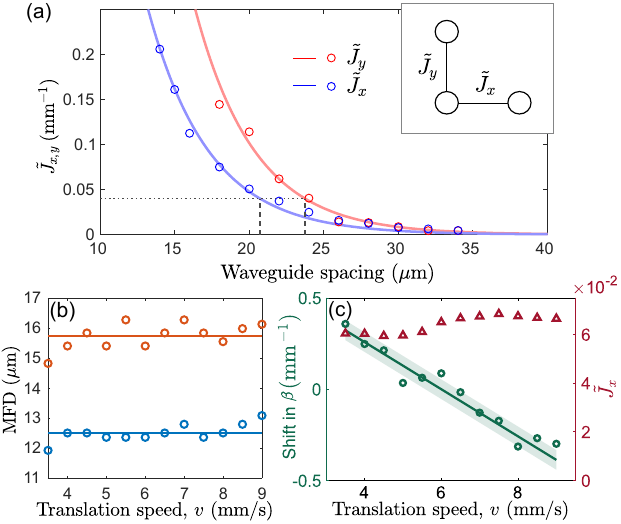}
\caption{(a) Measured variation of couplings along the vertical (red) and horizontal (blue) directions as a function of inter-waveguide spacing. The solid lines are exponential fits. The vertical dashed lines indicate the waveguide spacings in the square lattice that produces homogeneous bare couplings. (b) Experimentally measured variation of mode field diameters (MFDs) of a single isolated waveguide along the horizontal (blue circles) and vertical (red circles) directions as a function of translation speed of fabrication. The blue and red solid lines represent the mean MFDs. (c) Measured variation of propagation constant (green circles) as a function of translation speed with respect to $\beta(6 \text{ mm/s})$. Variation of the coupling constant (dark red triangles) as a function of translation speed. 
}
\label{LF_chara_fig}
\end{figure}

In this subsection, we discuss how the parameters of the lattice Hamiltonian are experimentally measured.
To characterize the variation of horizontal coupling $\tilde{J}_x(d)$ with inter-waveguide spacing $d$, we fabricate couplers, i.e., a set of two straight waveguides, with varying horizontal spacing. We estimate the coupling constant from the output intensity distribution and fit it with an exponential. 
For a given coupler with known interaction length, the coupling constant is obtained from the measured output powers at the two ports. The coupling $\tilde{J}_x$ decays exponentially with increasing waveguide spacing $d$; see the blue data in Fig.~\ref{LF_chara_fig}(a). Using a similar method, we obtain the exponential variation of $\tilde{J}_y$ with $d$. Using these calibrations, we choose the horizontal and vertical waveguide spacings [see the dashed lines in Fig.~\ref{LF_chara_fig}(a)] in our photonic lattice such that $\tilde{J}_x=\tilde{J}_y$.

As mentioned in the main text, the square-wave modulation of propagation constant was experimentally implemented by modulating the translation speed of fabrication. Translation speed variation can, in principle, affect the intensity distribution of the fundamental mode supported by the waveguide. We optimize the laser-writing parameters such that the variation of modal intensity pattern and inter-waveguide couplings is not significant. To demonstrate this, 
we first measure the mode field diameters (MFDs) along the horizontal $x$ (blue circles) and vertical $y$ (red circles) directions as a function of translation speed; see Fig.~\ref{LF_chara_fig}(b). Note that the MFD is larger along the vertical direction due to an elongated refractive index modification produce by laser writing. Importantly, the mean MFDs are found to be $12.5 \pm 0.3$ and $15.7 \pm 0.4 \, \mu$m. along the $x$ and $y$ directions, respectively. The errors indicate the standard deviations of the MFDs over speed range of interest.

To find the variation of coupling strength with propagation constant, we characterize a set of two-waveguide straight couplers. Both waveguides of each coupler are fabricated with the same translation speed, and inter-waveguide spacing is fixed ($d\!=\!19\,\mu$m) for all couplers in this set. In the translation speed range of interest, the coupling strength remains nearly constant with a standard deviation of $5.6\%$; see red triangles in Fig.~\ref{LF_chara_fig}(c).

Finally, we calibrate the peak-to-peak amplitude of the square-wave modulation ($2K$) as a function of translation speed $v$; see green circles in Fig.~\ref{LF_chara_fig}(c). 
To this end, we fabricate a set of two-waveguide couplers with different translation speeds. The reference waveguide is fabricated at $6$~mm/s speed, whereas the fabrication speed of the second waveguide is varied from $3.5$ to $9$~mm/s. The inter-waveguide spacing is kept fixed for all couplers.
The variation of $K$ with $v$ is found to be linear.
This variation can be expressed as $K=\beta(v)-\beta(6~{\text{mm/s}})=-S\, v$, where $\beta(6 ~{\text{mm/s}})$ is the reference value at $v=6$~mm/s, and $S$ is the slope, which is found to be $0.129$~mm$^{-2}\cdot$s. The standard deviation (green shade) in the estimated $\beta$ is $0.054$~mm$^{-1}$.
As mentioned in the main text, we use
$8.5$~mm/s and $4.0$~mm/s as the higher and lower
speeds, respectively, for the modulated photonic square lattices. From the coupler characterization, the mean $K$ is found to be $0.75\,\Omega$. We note that the experimental output intensity distribution matches well with numerics for $K=0.78\,\Omega$.

\section{Derivation of the effective Hamiltonian}
\label{LSec_Heff-derivation}

As mentioned in the main text, the on-site energy at the $\{m,\, n\}$ lattice site is modulated as $\beta_{m,n}(z) = m\Delta + K f(\Omega z + m\theta_x+n\theta_y)$.
Considering the gauge transformation  $\psi_{m,n} \!\rightarrow\! \Psi_{m,n}e^{i\int^z\text{d}z'\beta_{m,n}(z')}$, we can rewrite Eq.~\eqref{LE_Ham_Floquet} as
\begin{align}
i\dd{}{z}&\Psi_{m,n} = -\Big(J_x^{m,n}(z){}^*\Psi_{m+1,n}+J_x^{m-1,n}(z)\Psi_{m-1,n}\Big) \nonumber\\
&- \Big(J_y^{m,n}(z){}^*\Psi_{m,n+1} +J_y^{m,n-1}(z)\Psi_{m,n-1}\Big), \label{LE_Ham_Floquet_trans}
\end{align}
where
\begin{align}
J_{\alpha}^{m,n}(z) \!=\! \tilde{J}_{\alpha} \exp\Big[{-i\!\!\int^z\!\!\!\! \text{d}z' \big(\beta_{m+1-\alpha,n+\alpha}-\beta_{m,n}\big) \Big]} \,,
\label{LE_Ham_Floquet_Jz}
\end{align}
and $\alpha=0 \, (1)$ denotes the $x \, (y)$, respectively.
Expanding the square-wave function $f(u)$ in the following Fourier series,
\begin{align}
f(u) = \dfrac{4}{\pi}\sum_{p=0}^{\infty}\frac{1}{(2p+1)}\sin\Big((2p+1) u \Big),
\end{align}
the integrand in Eq.~\eqref{LE_Ham_Floquet_Jz} can be expressed as 
\begin{align}
(1-\alpha)\Delta+\dfrac{8K}{\pi}\sum_{p=0}^{\infty}\frac{1}{(2p+1)}\sin\big((2p+1)\theta_{\alpha}/2\big) \times \nonumber \\  \cos\big((2p+1)(\Omega z +m\theta_x+n\theta_y+\theta_{\alpha}/2)\big)\,. \nonumber
\end{align}
Denoting $A_{p,\alpha} = \dfrac{8K}{\pi\Omega(2p+1)^2}\sin\big((2p+1)\theta_{\alpha}/2\big)$, $\eta_{\alpha}^{m,n} = m\theta_x+n\theta_y+\theta_{\alpha}/2$, and $\Delta \!=\! \nu\Omega$ with $\nu\in\mathbb{Z}$, we can write

\begin{widetext}
\begin{align}
J_{\alpha}^{m,n}(z) =& \tilde{J}_{\alpha}\exp\Big[-i(1-\alpha) z\Delta-i\sum_{p=0}^{\infty}A_{p,\alpha}\sin\big((2p+1)(\Omega z +\eta_{\alpha}^{m,n})\big)\Big] \nonumber\\
=&\tilde{J}_{\alpha}\exp\Big[-i(1-\alpha) \nu\Omega z \Big]\times\prod_{p=0}^{\infty}\exp\Big[-iA_{p,\alpha}\sin\big((2p+1)(\Omega z +\eta_{\alpha}^{m,n})\big)\Big] \nonumber\\
=&\tilde{J}_{\alpha}\exp\Big[-i(1-\alpha) \nu\Omega z \Big]\times\prod_{p=0}^{\infty}\sum_{s_p=-\infty}^{\infty}\mathcal{J}_{s_p}(A_{p,\alpha})\exp\Big[\!\!-is_p(2p+1)(\Omega z+\eta_{\alpha}^{m,n})\Big] \nonumber\\
=&\tilde{J}_{\alpha}\sum_{\{s_p\}=-\infty}^{\infty}\Bigg[\prod_{p=0}^{\infty}\mathcal{J}_{s_p}(A_{p,\alpha})\Bigg]\!\!\times\! \exp\Big[\!\!-i\sum_{p} s_p(2p+1)\eta_{\alpha}^{m,n}\Big]\!\!\times\!\exp\Big[\!\!-i\big[(1-\alpha)\nu +\sum_{p} s_p(2p+1)\big]\Omega z\Big]. \label{LE_J_alpha_z}
\end{align}
\end{widetext}
The span of the indices in Eq.~\eqref{LE_J_alpha_z} are $p \in [0, \, \infty)$ and $s_p \in (-\infty, \, \infty)$. Here, $\{s_p\}$ denotes the set of all possible $s_p$, and the size of the set is determined by the total number of Fourier modes $(p)$ considered. To obtain the third line of the above equation, the Jacobi-Anger expansion has been used. 

To obtain the effective Hamiltonian in the high-frequency driving limit (i.e., $\Omega \gg \tilde{J}_{\alpha}$), we calculate the average value of $J_{\alpha}^{m,n}(z)$ over one driving period, $z_0=2\pi/\Omega$, as
\begin{widetext}
\begin{align}
&J_{\alpha}^{m,n} = \frac{1}{z_0}\int_0^{z_0}\text{d}z J_{\alpha}^{m,n}(z) \nonumber\\
& = \tilde{J}_{\alpha}\sum_{\{s_p\}=-\infty}^{\infty}\Bigg[\prod_{p=0}^{\infty}\mathcal{J}_{s_p}(A_{p,\alpha})\Bigg]\exp\Big[\!\!-i\sum_{p} s_p(2p+1)\eta_{\alpha}^{m,n}\Big]\!\!\times\! \frac{1}{z_0}\int_0^{z_0}\!\!\!\!\!\!\text{d}z\exp\Big[\!\!-i\big[(1-\alpha) \nu+\sum_{p} s_p(2p+1)\big]\Omega z\Big]. 
\end{align}
\end{widetext}
The integral in the above equation is non-zero only when $(1-\alpha)\nu + \sum_{p} s_p(2p+1)=0$. Hence, the effective coupling can now be written as,
\begin{align}
J_{\alpha}^{m,n} =& \exp\big[{i(1-\alpha) \nu\eta_{\alpha}^{m,n}}\big]\tilde{J}_{\alpha}\sum_{\{s_p\}=-\infty}^{\infty}\Big[\prod_{p=0}^{\infty}\mathcal{J}_{s_p}(A_{p,\alpha})\Big] \nonumber\\
=& J_{\alpha} \, \exp({i\phi_{\alpha}^{m,n}}),\label{LE_J_alpha_avg}
\end{align}
where
\begin{align}
\phi_{\alpha}^{m,n} \!=\! \nu(1-\alpha)\eta_{\alpha}^{m,n}, \, \, {\text{and}} \nonumber \\ 
J_{\alpha} \!=\! \tilde{J}_{\alpha}\sum_{\{s_p\}=-\infty}^{\infty}\Big[\prod_{p=0}^{\infty}\mathcal{J}_{s_p}(A_{p,\alpha})\Big]\, .
\label{LE_final_JJ}
\end{align}
with $(1-\alpha) \nu\!+\!\sum_{p} s_p(2p\!+\!1)=0$. Note that $\nu=0$ corresponds to the vertical $y$ direction, hence, the coupling in that direction does not have a coupling phase ($\phi_y^{m,n} = 0$); see Fig.~\ref{LF_model_fig}(a). However, for the horizontal ($x$) direction yielding $\phi_x^{m,n} = \phi_{m,n} = \nu(m\theta_x+n\theta_y+\theta_x/2)$. As a result, the flux per plaquette, 
$\Phi_{m,n} = \nu\theta_y$ which is independent of the site indices $m$ and $n$ implying the realization of a uniform synthetic magnetic flux.

\begin{figure}
\includegraphics[width=1\linewidth]{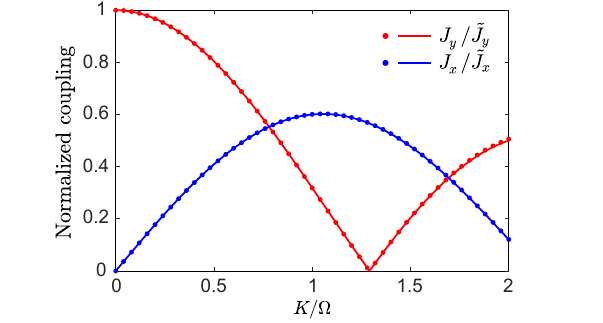}
\caption{
Analytically calculated normalized effective couplings along the vertical (red dots) and horizontal (blue dots) directions considering $p \!=\! 2$ and $-5\leq s_p\leq 5$.
The solid lines are the corresponding numerical results at high-frequency driving $\Omega/J=100$.
}
\label{LF_SquareDrive_num_n_ana}
\end{figure}

Although $p$ runs from $0$ to $\infty$, and $s_p$ runs from $-\infty$ to $\infty$, truncating the Fourier series and the Jacobi-Anger expansion to a few leading terms can provide a good agreement between $J_{\alpha}$ in Eq.~\eqref{LE_final_JJ} and the numerically calculated effective couplings at high frequency.
As shown in Fig.~\ref{LF_SquareDrive_num_n_ana}, an excellent agreement between numerics and the analytical expression is obtained by considering
only three leading Fourier components ($p \!\leq\!2$) and $-5\leq s_p\leq 5$ for the Jacobi-Anger expansion.

\section{High-frequency regime of the experimental driving}\label{highfreq}

\begin{figure}
\includegraphics[width=1\linewidth]{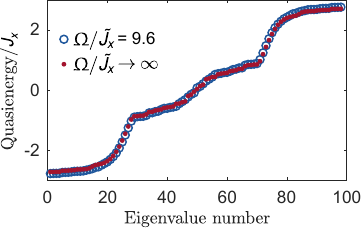}
\caption{Quasienergy spectrum at the experimental driving frequency $\Omega/\tilde{J}_y=9.62$ (blue circles).
Dark red dots corresponds to the high-frequency limit. The agreement
shows that the experiment is in the high-frequency limit $\Omega/\tilde{J}_y\rightarrow \infty$.
}
\label{LF_floquet_n_toy_spectrum}
\end{figure}

In the high-frequency limit, $\Omega \gg \tilde{J}$, the driven lattice described in the main text reduces to a Hofstadter model with a flux of $\pi/2$ per plaquette. In the experiment, we realized
$\Omega/\tilde{J}_y = 9.62$. To verify that this $\Omega$ value lies in the high-frequency regime, we compare two spectra of the $14\times 7$ lattice
(Fig.~\ref{LF_floquet_n_toy_spectrum}).
For the experimental parameters, we compute the
Floquet operator $\hat{U}(z_0)$ over one modulation period $z_0=2\pi/\Omega$, and diagonalize it. The quasienergies are given by $\varepsilon_q=-\arg(\lambda_q)/z_0$ where $\lambda_q$ is the $q$-th eigenvalue of $\hat{U}(z_0)$, defined modulo $\Omega$ (blue circles).
From the same operator, we define the effective
Hamiltonian $\hat{H}_{\text{eff}}=(i/z_0)\ln \hat{U}(z_0)$ and extract the magnitude of the nearest-neighbor couplings. 
We then construct a static Hamiltonian containing these nearest-neighbor only couplings, and the phase for each coupling $\phi_{m,n}$ is determined analytically, as discussed in the main text (see also Sec.~\ref{LSec_Heff-derivation}). 
Using the static Hamiltonian, we calculate the spectrum as shown by dark red dots in Fig.~\ref{LF_floquet_n_toy_spectrum}. This static model corresponds to the high-frequency limit of the drive.

The two spectra agree closely, including the two gaps in which we observe
edge states. Corrections that appear at finite $\Omega$, such as longer-range
couplings and additional phase or on-site terms, are therefore negligible, and
$\hat{H}_{\text {eff}}$ is well described by the ideal Hofstadter model.

\section{Phase dependence of the first moment of intensity at edge $C(\phi_{\rm rel})$} 
\label{LSec_1st_intensity_moment}

As mentioned in the main text, the directional flow of light can be captured by the first moment of intensity at the lattice edge $C(\phi_{\text{rel}})$, where $\phi_{\text{rel}}$ is the relative optical phase of the two-site excitation.
In this section, we derive the dependence of $C(\phi_{\text{rel}})$ on the relative phase. The
result relies only on the linearity of light propagation in the waveguide array.

We describe the optical field in the lattice as $|\psi(z)\rangle=\sum_n \psi_n(z)\,|n\rangle$, where $|n\rangle$ denotes the guided mode of the waveguide $n$. The evolution of the optical field, governed by Eq.~\eqref{LE_Ham_Floquet}, can be written as $|\psi(z)\rangle = \hat{U}(z)|\psi_0\rangle$, where $|\psi_0\rangle = \frac{1}{\sqrt{2}}\big(|a\rangle + e^{i\phi_{\text{rel}}}|b\rangle\big)$ is the initial state. The horizontal positions of two adjacent launching waveguides are denoted by $a$ and $b$. To calculate $C(\phi_{\text{rel}})$, we define a projection operator, $\hat\Pi_{\mathcal E}=\sum_{n\in\text{edge}}|n\rangle\langle n|$, to pick the modal amplitude from the edge waveguides of the lattice. Now, we can write the first moment of intensity at the edge as
\begin{align}
C(\phi_{\rm rel}) = \langle\psi_0|\hat D|\psi_0\rangle,
\label{LE_def_C}
\end{align}
where $\hat{D} = -\hat{U}^{\dagger}\hat{\Pi}_{\mathcal{E}}^{\dagger}\hat{x}_{\mathcal{S}}\hat{\Pi}_{\mathcal{E}}\hat{U}$.
Here $\hat{x}_{\mathcal{S}} = \hat{x}-x_0\mathbf{1}$ is the shifted position operator in the horizontal direction, $x_0$ is the shift in the position that sets the origin at the middle of the two-site excitation. Expanding Eq.~\eqref{LE_def_C}, we obtain
\begin{align}
C(\phi_{\rm rel})
  \!=\! \frac{1}{2}\left(
     D_{aa}
     + e^{i\phi_{\rm rel}} D_{ab}
     + e^{-i\phi_{\rm rel}} D_{ba}
     + D_{bb}
     \right),
  \label{LE_def_C_expanded}
\end{align}
with $D_{\alpha\beta} = \langle\alpha|\hat{D}|\beta\rangle$.
Since $\hat D$ is Hermitian, the diagonal elements $D_{aa}$ and $D_{bb}$ are real, and $D_{ba}=D_{ab}^{*}$. Writing $D_{ab}$ as $D_{ab} = |D_{ab}|\,e^{i\theta}$ we get,
\begin{align}
  e^{i\phi_{\rm rel}} D_{ab} + e^{-i\phi_{\rm rel}} D_{ab}^{*}
  &= 2|D_{ab}|\cos(\phi_{\rm rel}+\theta) \nonumber
  \label{eq:S_re}
\end{align}
Finally, we write
\begin{equation}
  C(\phi_{\mathrm{rel}}) = c_0 + c_1 \cos(\phi_{\mathrm{rel}} + \theta)
  \label{LE_def_C_expression}
\end{equation}
with $c_0 = (D_{aa}+D_{bb})/2$,
and $c_1 = |D_{ab}|$. For $C(\phi_{\rm rel})>0$, the intensity is large on the left side of the excitation compared to the right side, and vice versa.

\bigskip
\clearpage

\end{document}